\documentclass[
  twocolumn,english,aps,pra,
  superscriptaddress,amsmath,amssymb,floatfix,nofootinbib,longbibliography
]{revtex4-2}

\usepackage{amsthm}
\usepackage{amsfonts}
\usepackage{siunitx}
\usepackage{amsmath}
\usepackage{amssymb}
\usepackage{graphicx}
\usepackage{verbatim}
\usepackage[colorlinks]{hyperref}
\usepackage{tikz}
\usepackage{pgfplots}
\usepackage{adjustbox}
\usepackage{braket}
\usepackage{xcolor}
\usepackage{physics}
\usepackage{amssymb} 
\usepackage{graphicx}
\usepackage{dcolumn}
\usepackage{bm}
\usepackage{mathtools}
\usepackage{hyperref}
\usepackage{mathrsfs}
\usepackage{dashrule}
\usepackage{caption}
\usepackage{listings}
\usepackage{subcaption}
\usepackage{quantikz}
\usepackage{algorithm}
\usepackage{algpseudocode}

\usepackage[many]{tcolorbox}

\usepackage[font=small,labelfont=bf,
   justification=justified,
   format=plain]{caption} 
   
\definecolor{linkcolor}{RGB}{0,83,166}
\hypersetup{
  colorlinks = true,
  allcolors = {linkcolor}
}

\begin{document}

\title{Pathological Examples of Quantum Phase Estimation Ringing Error}

\author{Elijah Pelofske}
\email[]{epelofske@lanl.gov}
\affiliation{Quantum \& Condensed Matter Physics, Los Alamos National Laboratory, Los Alamos, NM, 87545, USA}
\affiliation{Center for Quantum Computing, Los Alamos National Laboratory, Los Alamos, NM, 87545, USA}

\author{Stephan Eidenbenz}
\affiliation{Information Sciences, Los Alamos National Laboratory, Los Alamos, NM, 87545, USA}
\affiliation{Center for Quantum Computing, Los Alamos National Laboratory, Los Alamos, NM, 87545, USA}

\begin{abstract}

We describe time evolution choices in standard Trotterized Quantum Phase Estimation (QPE), where the goal is to compute the minimum eigenvalue of a quantum Hamiltonian, which result in surprisingly large eigenvalue estimation errors. 
This occurs due to the inherent ringing in standard QPE, which becomes maximally amplified for evolution times that place the QPE phase in between two grid-points because of boundary discontinuity effects, and small evolution times then cause coarse energy resolution further amplifying decoded eigenvalue errors. In addition to spectral leakage, these mid-point evolution times also naturally maximize phase discretization error. 
We show that these pathological unitary evolution times can result in ringing, with $14$ phase qubits, which translates into eigenvalue estimates whose absolute magnitude are up to four orders of magnitude greater than either the true minimum or maximum eigenvalues of a quantum Hamiltonian, with a probability that is dependent on the exact time evolution used. This ringing error is an inherent property of standard Hadamard-initialized phase register QPE, and is not due to other types of QPE error such as Trotter error or imperfect initial state overlap. 
This evolution time choice is pathological in the sense that it is an extremely careful choice, which in fact requires knowing the minimum eigenvalue, and therefore does not report average case or best case QPE error rates. Instead, this shows worst-case evolution time parameter setting of QPE, and further motivates the use of existing techniques such as evolution time randomization, tapered coherent QPE, and optimizing the time evolution.

\end{abstract}

\maketitle

\section{Introduction}
\label{section:Introduction}

Quantum Phase Estimation~\cite{nielsen2010quantum, kitaev1995quantummeasurementsabelianstabilizer, Abrams_1999, Dob_ek_2007} is a quantum algorithm with a wide variety of applications and use-cases, particularly as a sub-routine in other quantum algorithms~\cite{aspuru2005simulated, whitfield2011simulation, PhysRevA.79.062314, j26w-w48j, Kivlichan_2020, PhysRevX.6.031007, PhysRevLett.103.150502, 365700, Shor_1997}. One of the most consequential applications of QPE is the computation of the minimum eigenvalue of exponentially large matrices, in the form of quantum Hamiltonians~\cite{Campbell_2021, Reiher_2017}. Here, we focus on this task of minimum eigenvalue computation using QPE.

QPE converts an eigenstate of a Hamiltonian of interest into a digitized readout of the eigenvalue of that eigenstate. In the context of computational methods for physical sciences, QPE can reliably estimate the minimum eigenvalue of a quantum Hamiltonian, provided an initial state with sufficient overlap with the ground-state can be efficiently prepared. This minimum-eigenvalue finding capability is one of the most anticipated capabilities of large-scale quantum computers. Because the QPE circuits are very deep and require executing many quantum instructions, quantum error corrected quantum computers of a large scale must be utilized to run QPE on physical Hamiltonian models of interest~\cite{Fomichev_2024, loaiza2026quantumalgorithmsimulatingresonant, Steudtner_2023}. Trotterized QPE works by controlling the approximated unitary time dynamics of $e^{i H t}$ by an ancilla phase qubit, for increasing powers of 2 of evolution time on additional phase qubits as more precision is required. These $m$ phase qubits thus determine the precision of the digitized readout of the phase, which is then translated into an eigenvalue estimate.

One of the often-overlooked input parameters to QPE is the time evolution $t$, used in the $e^{i H t}$ computation. This evolution time can be chosen in such a way that minimum-eigenvalue computation accuracy can be greatly improved, as we recently showed in ref.~\cite{pelofske2026learningintegerwindingevolution}, independently of how large $m$ is. However, it is also the case that certain evolution times can result in standard QPE having extremely high error rates in the computation of minimum eigenvalues. These evolution times are not average case at all; knowing them exactly requires having already determined the minimum eigenvalue, and in general the maximum eigenvalue, of the quantum Hamiltonian of interest. Here, we introduce what these pathological evolution times are, and what error magnitudes and probabilities they induce. This is another way of showing that evolution times in QPE are incredibly important for the overall performance of the algorithm~\cite{pelofske2026learningintegerwindingevolution, pelofske2026numericalexperimentsparametersetting}. The QPE variant that we focus on here is the original QPE version~\cite{nielsen2010quantum, kitaev1995quantummeasurementsabelianstabilizer, Abrams_1999} where the phase qubit register uses Hadamard gates to initialize each ancilla; no advanced taper states~\cite{Patel_2026} are used here. Spectral leakage, also known as ``ringing'', in standard QPE is a well known phenomenon and algorithmic issue~\cite{Fomichev_2024, Sakuma_2024, Chappell_2011}.

There are related notions of ringing, error sources, or phase ``side-lobes'' in QPE which can produce non-physical eigenvalue estimates or in general inaccurate estimates of eigenvalues, namely Trotter error (imperfect approximation of $e^{i H t}$)~\cite{Li_2022, Babbush_2015, pelofske2026effectstrottererrordigitization}, or initial states which are not a single eigenstate such as the ground-state but instead have overlap with a combination of different eigenstates. Here, we do not consider either of these error sources. These error sources are important and consequential, but the point that we make here is that substantial ringing produced by boundaries that exist in the standard QPE algorithm can produce surprisingly high error magnitudes.

\section{Methods}
\label{section:methods}

The computational goal that we aim to use QPE for is to compute the minimum eigenvalue of a quantum Hamiltonian $\mathcal{H}$. We denote the minimum eigenvalue as $E_0$ and the largest eigenvalue as $E_{\max}$. Each eigenvalue and an evolution time $t$ are translated into a phase $\phi \in [0, 1)$. The error source that we consider here is not due to phase wrapping, and indeed we enforce the maximum evolution time that prevents phase wrapping $t_{\max} = \frac{\pi}{ |E_0| }$. Because we use a perfect ground-state, we do not consider $E_{\max}$ when specifying $t_{\max}$. 

For a perfect eigenstate, the full QPE probability distribution, from refs.~\cite{kaye2006introduction, Chappell_2011}, equivalently described as a Fej\'{e}r kernel~\cite{1455106}, is defined by 

\begin{equation}
    \label{equation:px_QPE_ideal}
    p(x) = \frac{1}{2^{2m}} \frac{ \sin^2(\pi(2^m \phi - x)) } {\sin^2 (\pi (\phi - x/2^m))}, 
\end{equation}

where $\phi$ is the true optimal phase, in the sense that this is the true physical phase given by $E_0$ and a choice of $t$. Eq.~\eqref{equation:px_QPE_ideal} is specifically only true for ``rectangular-window QPE'' (as opposed to other possible QPE taper states~\cite{Rendon_2022, Patel_2026, Sakuma_2026, harrigan2024expressinganalyzingquantumalgorithms, apel2025reducingquantumresourcesobservable}), where each phase qubit is initialized with a single Hadamard gate. There exists a measurable phase integer $x$ which is closest to the real-valued $\phi$, and we can enumerate over all $x \in \{0, 1,\ldots, 2^m-1\}$ bit configurations in order to compute the full phase probability distribution. To this end, we consider the computational task where we intend to find the minimum eigenvalue $E_0$, and thus the initial state of the QPE unitary evolution register is a perfect ground-state. $\phi$ corresponds to this minimum eigenvalue. However, we then choose evolution times that place the QPE phase exactly in-between two phase gridpoints. Here, ``grid-points'' refers to each of the $2^m$ phase bitstrings. In the Qiskit-based~\cite{javadiabhari2024quantumcomputingqiskit, matthew_treinish_2026_18992040} implementation on which these calculations are based in~\cite{pelofske2026numericalexperimentsparametersetting}, half of the phases are allocated to positive values and half of the phases are allocated to negative values. Thus, for a given $m$ phase-qubit QPE circuit, there are exactly $2^{m-1}$ choices of the evolution time $t$ which places the QPE phase exactly in between two phase digitizations. In cases where the eigenspectrum is not symmetric and the initial state can have overlap with the entire spectrum, then $t_{\max}$ would need to be defined to include $E_{\max}$, and therefore the number of these pathological evolution times could be not strictly $2^{m-1}$. However, here we focus on the (perfect) ground-state initial state case and generally assume a symmetric eigenspectrum for simplicity of showing fundamental QPE properties.

The spacing between adjacent phases is $\Delta \phi = \frac{1}{2^m}$, and the spacing in terms of evolution time is $\Delta t = \frac{2 \pi}{ 2^m |E_0|}$. Thus, if we index each mid-point by $k = 0, 1 \ldots, 2^{m-1}-1$, the mid-point evolution times are

\begin{equation}
    \label{equation:in_between_times}
    t_k = \frac{(2k+1) \pi}{2^m |E_0|}. 
\end{equation}

Two neighboring phases are $\phi_1 = \frac{j}{2^m}$ and $\phi_2 = \frac{j+1}{2^m}$, where $j$ indexes phase grid-points $\{0, 1 \ldots, 2^{m}-1\}$, and phases are periodic modulo 1, thus the midpoint phase is 

\begin{equation}
    \label{equation:in_between_times_phase}
    2^m \phi_j = j + \frac{1}{2}. 
\end{equation}. 

Substituting this into Eq.~\eqref{equation:px_QPE_ideal}, and because $j$ and $x$ are both integers, the probability distributions at every pathological midpoint evolution time are

\begin{equation}
    \label{equation:px_QPE_ideal_pathological}
    p(x) = \frac{ 1 } { 2^{2m}\sin^2 (\pi (\phi - x/2^m))}. 
\end{equation}

These evolution times can be described as producing a maximum of Shannon entropy, see ref.~\cite{pelofske2026learningintegerwindingevolution}. This is opposite from the evolution times that align the phase with a grid-point~\cite{pelofske2026learningintegerwindingevolution}. These in-between gridpoint times can be exactly chosen by knowing the minimum eigenvalue of a quantum Hamiltonian. These pathological evolution times cause substantial ringing, also known as spectral leakage. The underlying reason why is because these times are causing a type of boundary discontinuity Fourier transform effect. So as to illustrate this boundary discontinuity ringing effect, we report statistics on all $2^{m-1}$ evolution times, for each $m$ considered.

In practical quantum simulation, each QPE circuit execution produces a measurement of the $m$ phase qubit register, which is then translated into a phase as $\phi_x = \frac{x}{2^{m}} \in [0, 1)$, which is then shifted 

$$
\bar{\phi}_x =
\begin{cases}
\phi_x, & \phi_x \le \frac{1}{2}, \\[2mm]
\phi_x - 1, & \phi_x > \frac{1}{2}.
\end{cases}
$$

Thus the eigenvalue estimate is

$$
\hat{\lambda} = \frac{2 \pi}{t} \bar{\phi_x}. 
$$

The procedure that we follow here is, for each in-between grid-point evolution time, enumerate over all possible $2^m$ phase configuration measurements, and then compute the decoded eigenvalue estimate for each one of those phases $\hat{\lambda_i}$, as well as the probability of measuring each of those phases $p_i$ given by Eq.~\eqref{equation:px_QPE_ideal}. The phase decoding into eigenvalues at different evolution times is important because the effective eigenvalue error magnitudes and probabilities can be greatly affected, especially when $t$ is small, because of the energy resolution that different evolution times provide. 
Given the distribution of eigenvalue estimates, we define several simple error measures to demonstrate the substantial ringing that occurs at these evolution times. Each of these error measures are intended to show how substantial non-physical eigenvalue estimates can be generated, meaning, eigenvalue estimates that are well outside of the eigenvalue spectral range $E_0$ to $E_{\max}$.

\begin{figure}[ht!]
    \centering
    \includegraphics[width=0.999\linewidth]{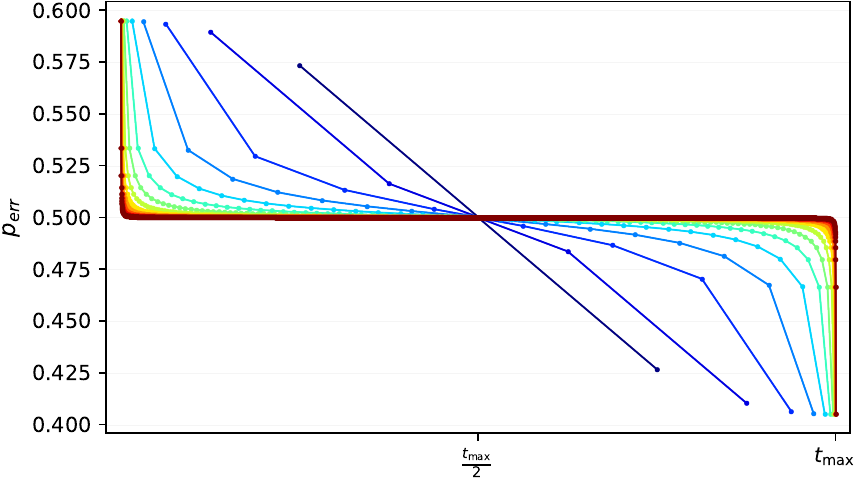}
    \includegraphics[width=0.999\linewidth]{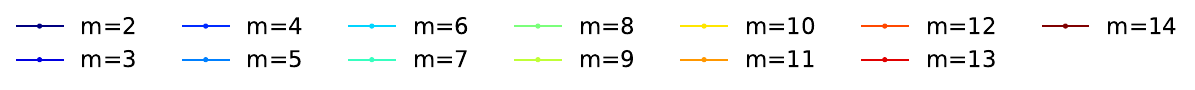}
    \caption{Total probability of QPE at these pathological evolution times producing an eigenvalue estimate which is entirely outside of the spectral range of the quantum Hamiltonian. The y-axis plots the error quantity defined by Eq.~\eqref{equation:total_non_physical_probability}. }
    \label{fig:non_physical_error_probability}
\end{figure}

\begin{figure*}[ht!]
    \centering
    \includegraphics[width=0.49\linewidth]{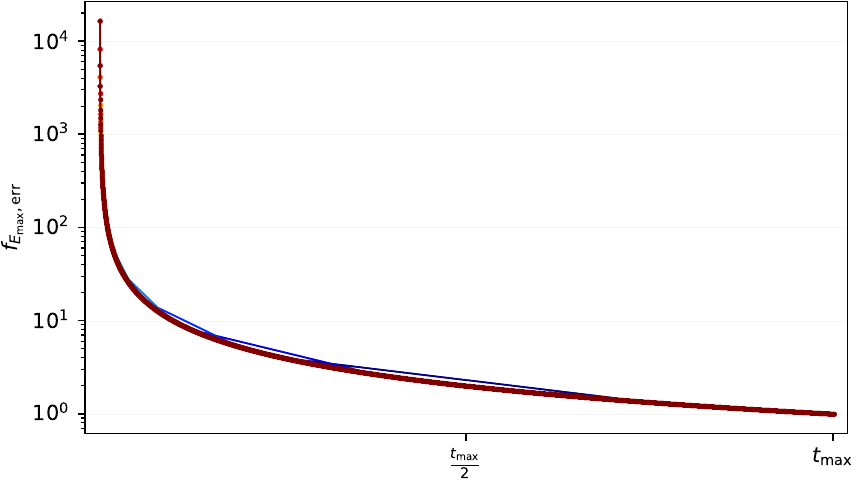}
    \includegraphics[width=0.49\linewidth]{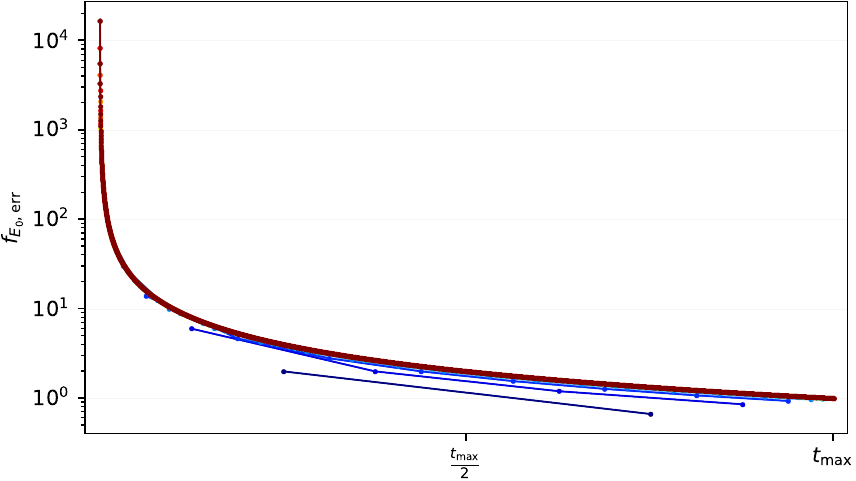}
    \includegraphics[width=0.69\linewidth]{figures/legend.pdf}
    \caption{These plots report the absolute maximum ratio between a pathological-evolution-time QPE phase, which is subsequently decoded into an eigenvalue estimate, and the true minimum eigenvalue defined by Eq.~\eqref{equation:min_eig_ratio} (right), and the true maximum eigenvalue error ratio defined by Eq.~\eqref{equation:max_eig_ratio} (left). These ratios are quite staggering; the worst-case spectral leakage QPE error can reach up to a multiple of the minimum, or maximum, eigenvalue which is four orders of magnitude less than, or more than, the true physical eigenvalue. This property is strongly dependent on the evolution time that is used. The reason for these eigenvalue ratio errors being very large when $t$ is small is because the energy resolution is very poor, and eigenstates can not be differentiated even if $m$ is increased substantially. }
    \label{fig:ringing_QPE_errors}
\end{figure*}

The first measure we define is the total probability of phases being outside of the spectral range of the Hamiltonian; 
\begin{equation}
    \label{equation:total_non_physical_probability}
    p_{err} = \sum_{i: \hat{\lambda_i} < E_0 }^{2^m} p_i + \sum_{i: \hat{\lambda_i} > E_{\max} }^{2^m} p_i. 
\end{equation}

$p_{err}$ accounts for ringing error, as well as the discretization error that is inherent to the $m$-bit representation of $\phi$. The discretization error is also maximized at these pathological evolution times because there are two phases which are equidistant from $\phi$~\cite{pelofske2026learningintegerwindingevolution, pelofske2026numericalexperimentsparametersetting}.

Next, we define ratios of how much smaller the smallest eigenvalue estimate is compared to $E_0$, and how much larger the largest eigenvalue estimate is compared to $E_{\max}$, using the set of $2^m$ eigenvalue estimates $\{ \hat{\lambda_i} \}$;

\begin{equation}
    \label{equation:max_eig_ratio}
    f_{E_{\max},\mathrm{err}} = \frac{\vert \max\{ \hat{\lambda_i} \} \vert}{\vert E_{\max} \vert},
\end{equation}

\begin{equation}
    \label{equation:min_eig_ratio}
    f_{E_0,\mathrm{err}} = \frac{\vert \min\{ \hat{\lambda_i} \} \vert}{\vert E_{0} \vert}.
\end{equation}

$p_{E_{\max},\mathrm{err}}$ is the probability of measuring the phase that results in the $f_{E_{\max},\mathrm{err}}$ error, and similarly $p_{E_0,\mathrm{err}}$ is the probability of measuring the $f_{E_0,\mathrm{err}}$ error. Eq.~\eqref{equation:max_eig_ratio} and Eq.~\eqref{equation:min_eig_ratio} use the simplifying assumption that $E_{0}$ and $E_{\max}$ are not zero, so as to illustrate specific properties of QPE ringing spectral leakage. Each of these error quantities is a ratio and therefore values much larger than 1 demonstrate substantial ringing.

\begin{figure*}[ht!]
    \centering
    \includegraphics[width=0.49\linewidth]{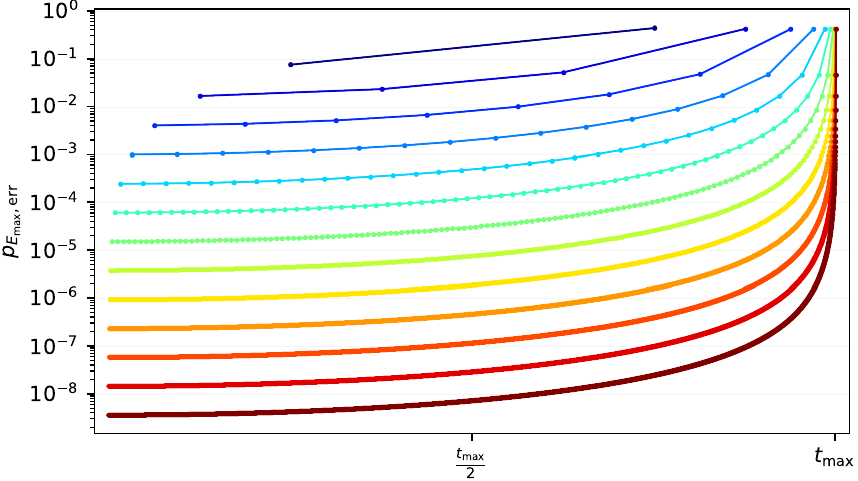}
    \includegraphics[width=0.49\linewidth]{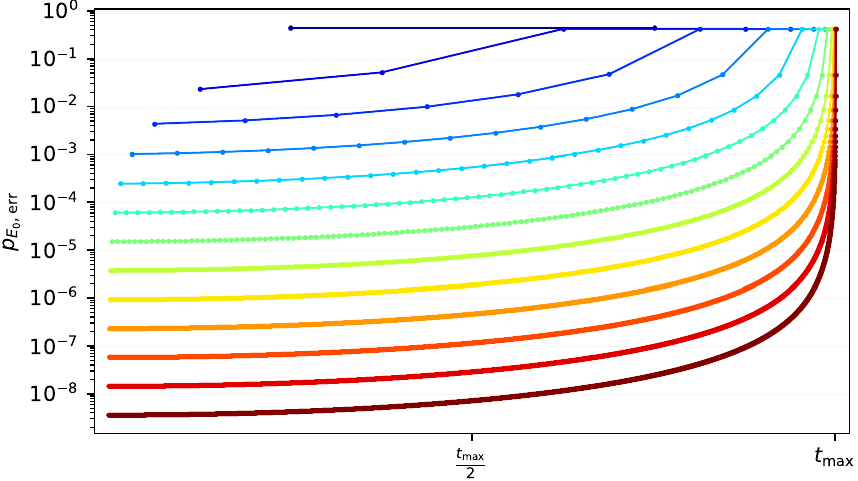}
    \includegraphics[width=0.69\linewidth]{figures/legend.pdf}
    \caption{The maximum probability of this pathological error phase being measured approaches $4/\pi^2$ as $m$ increases and as $t$ approaches $t_{\max}$. However, this maximum probability error only occurs at the evolution time $t$ that places the phase in between the last two grid-points before phase wrapping occurs; in other words, just prior to $t_{\max}$.   }
    \label{fig:ringing_probability}
\end{figure*}

\section{Results}
\label{section:Results}

Because the properties being demonstrated here are of the probability distribution of the phases, the error properties are largely independent of the exact quantum Hamiltonian that is simulated using QPE. In fact, the properties that we describe here are dependent only on $t$ and $m$, under the assumption of a symmetric eigenspectrum of $|E_0| = E_{\max}$. An asymmetric eigenspectrum has ringing error properties similar to what we describe here, however, the exact ringing error quantities could then also be asymmetric. These properties extend to arbitrarily large $m$; here we focus on up to $m=14$. This independence relative to the quantum Hamiltonians is also true because Trotter error is not considered here, and neither is imperfect initial state preparation; we assume the initial state is a perfect ground-state. All reported quantities have no finite sampling error. 

First, we report the overall total probability of QPE phases being outside the true spectral range of the Hamiltonian, defined by Eq.~\eqref{equation:total_non_physical_probability}. This total error rate we consider to be QPE producing non-physical eigenvalue estimates -- specifically non-physical in the sense of being outside the spectrum of the matrix of interest. Fig.~\ref{fig:non_physical_error_probability} reports this total error probability. This shows notably that the error probability depends heavily on the total evolution time that is used and that, this non-physical error rate is substantial. Moreover, if a time near $t_{\max}$ is used, the error rate decreases to near $4/\pi^2$. Times near $t_{\max}$ would be the best choice of evolution time under most circumstances of running QPE, in a non-pathological-evolution time setting, because they allow for more phase space (e.g., bins) to differentiate eigenphases if the initial state overlap is imperfect. 
The key observation here is that for any choice of a pathological evolution time, much of the estimated spectra will be non-physical. 
Although these error rates could still be manageable, next we consider how far away from the physical eigenvalue spectra these phase estimates can become.

\begin{figure*}[ht!]
    \centering
    \includegraphics[width=0.49\linewidth]{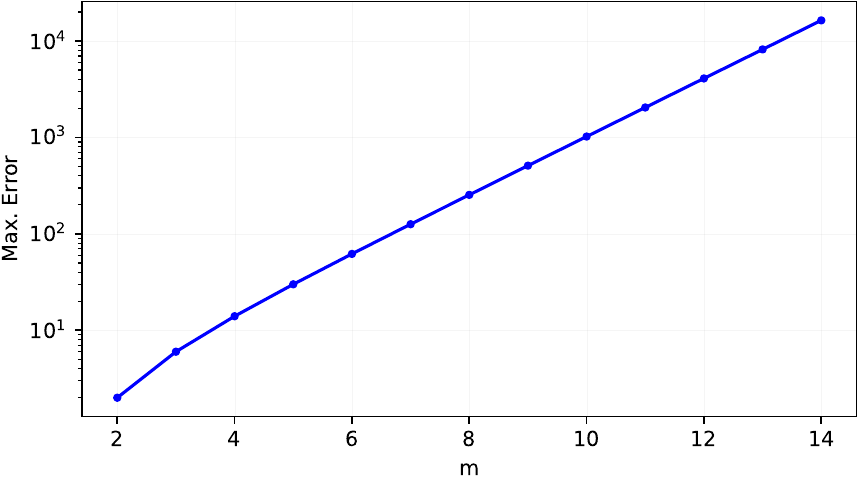}
    \includegraphics[width=0.49\linewidth]{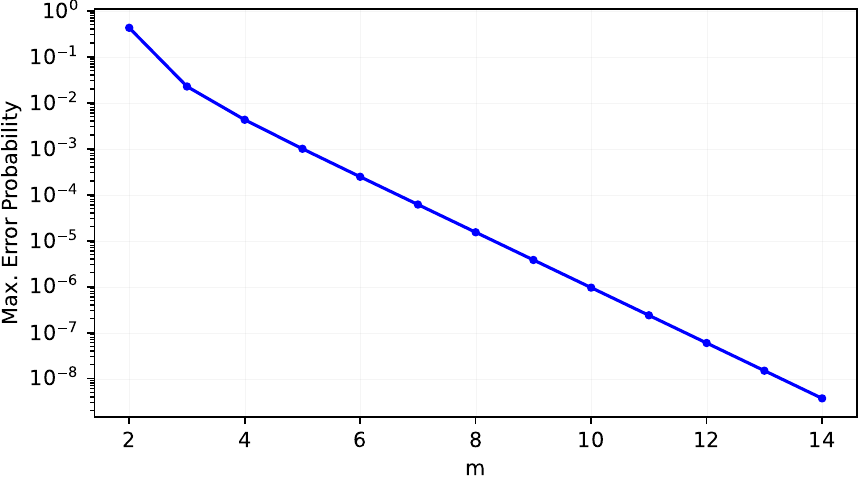}
    \caption{ The exponential scaling of the maximum eigenvalue ratio errors (specifically Eq.~\eqref{equation:min_eig_ratio}) (left) is $2^{m}$ and the exponential scaling of the probability of measuring that maximum error (right) is $2^{-2m}$. The maximum error is measured over all of the pathological evolution times, for each $m$. These highest magnitude errors all occur at the smallest evolution times (see Fig.~\ref{fig:ringing_QPE_errors}).  }
    \label{fig:scaling_of_worst_case_estimates}
\end{figure*}

A natural question following Fig.~\ref{fig:non_physical_error_probability} is what are the absolute highest multiplicative error phases, and what the probabilities are for measuring these phases. The approach we use here is to calculate a ratio of how much smaller than the smallest eigenvalue can phases become, and how much larger than the largest eigenvalue can the phases become, as defined by Eq.~\eqref{equation:max_eig_ratio} and Eq.~\eqref{equation:min_eig_ratio}. These error rate ratios are plotted in Fig.~\ref{fig:ringing_QPE_errors}, and the corresponding probabilities for these specific phases are reported in Fig.~\ref{fig:ringing_probability}. This shows that there is a clear tradeoff here. For larger and larger $m$, very small evolution times result in incredibly large eigenvalue ratio errors, but the probability of measuring those phases becomes very small. On the other hand, large evolution times result in the worst-case spectral leakage errors being much closer to the physical spectrum, and at fairly high probabilities. Fig.~\ref{fig:scaling_of_worst_case_estimates} reports the scaling as a function of $m$ of both the probabilities and error-ratios for these pathological evolution times, which shows that the magnitude of the worst-case eigenvalue ratio errors exponentially increase with $m$, but their probability exponentially decreases with $m$. So as to avoid phase wrapping, in practice QPE would use some bounds on the spectral range, or minimum eigenvalue, of the Hamiltonian to then choose an appropriate total evolution time~\cite{pelofske2026numericalexperimentsparametersetting}. Notably the highest eigenvalue ratio error ringing cases here are at the small evolution times, which is where the in practice (bound derived) evolution times would be typically, because these bounds are not necessarily very close to the true physical eigenvalues.

The phase bitstring that corresponds to the highest eigenvalue ratio error decoded (minimum) eigenvalues, which only occur at the smallest evolution times that are in between two gridpoints, is of the form $10\ldots 01$ ($11$ for $m=2$).

These pathological evolution times produce probability distributions where the two adjacent phases occur with a probability of approximately $4/\pi^2$ in the large $m$ limit. This is why in Fig.~\ref{fig:ringing_probability} the absolute maximum and minimum error-magnitude probabilities approach $4/\pi^2$. This is due to an artifact of the numerical implementation; finite floating point differences will always choose one of the adjacent phases over the other which is why the error probabilities approach $4/\pi^2$ as opposed to $8/\pi^2$. Moreover, at these boundaries, the ringing then includes every phase -- unlike when the evolution time aligns with a grid-point and all probabilities go to zero except the true phase~\cite{pelofske2026learningintegerwindingevolution}. Thus, because all possible $2^m$ phases have a non-zero probability of being measured, the absolute maximum eigenvalue ratio error cases will always also have a non-zero probability although it will become quite small as $m$ increases. The probability distribution changes as $m$ increases because more phases exist in the computation, but the two adjacent phases, combined, approach a probability of $8/\pi^2$. Importantly, in the description of these ringing errors here we have focused on the cases where absolute maximum or minimum eigenvalues are used. However, it is also the case that the probabilities of the most likely phases are $\approx 4/\pi^2$. Therefore, decoding the eigenvalues produced from a QPE run, at these evolution times, using a maximum-measured-probability (as opposed to using the absolute minimum eigenvalue sampled), could produce much lower error rates although with a maximum of phase discretization error. 
The primary message that we highlight is that the evolution time can be an important consideration in QPE, and if used in such a way that substantial ringing is generated, the apparent eigenvalue estimates produced can frequently be ``non-physical'' in the sense of being outside the true spectral range of the Hamiltonian. 

For all of the reported error measures (Figs.~\ref{fig:non_physical_error_probability}, \ref{fig:ringing_QPE_errors}, \ref{fig:ringing_probability}), there is a strong dependence on time. This is because the energy resolution substantially impacts the decoded eigenvalues, but the ringing effect is not changed by changing $t$. Instead, small $t$ values cause a coarse energy resolution and thus when decoded into eigenvalues there is also considerable error in the ``energy-bins''. This is why the error measures in Figs.~\ref{fig:non_physical_error_probability},~\ref{fig:ringing_QPE_errors} decrease as $t$ approaches $t_{\max}$.

\section{Discussion and Conclusion}
\label{section:conclusion}

Here we identify a mathematical property of ``textbook'' QPE which produces extremely large eigenvalue ratio errors, and is pathological in the sense that this condition only occurs when evolution times are chosen which intentionally are in between phase gridpoints. This means the pathological evolution time choice is Hamiltonian specific. This condition is pathological for two reasons; the first is that the times are real values specified to very high accuracy which induce these properties which means that the probability of using these precise evolution times by chance is effectively zero. The second is that knowing these times exactly a-priori requires knowing the minimum eigenvalue $E_0$, which is the very problem which we intend to use QPE to solve. Moreover, this property of standard QPE is actually known by the fundamental properties of QPE~\cite{kaye2006introduction}, here we highlight that this extreme type of failure mode exists and what the exact properties are. The reason that this ringing error is important to consider is because evolution times chosen by chance that are near to these midpoint times can also produce substantial ringing errors (see Ref.~\cite{pelofske2026learningintegerwindingevolution} for detailed Shannon entropy phase ringing distributions). In other words, it is not necessary for the evolution times to be at these exact in-between values for ringing error to be substantial. Even the simple technique of randomizing the evolution times used would mitigate the impact of ringing error~\cite{pelofske2026learningintegerwindingevolution} (note that this is distinct from the notion of randomizing time evolution when implementing product formula approximations of $e^{i H t}$~\cite{G_nther_2026, Childs_2019}).

Interestingly, approximately finding these pathological evolution times can actually be useful to improve the accuracy of QPE. Ref.~\cite{pelofske2026learningintegerwindingevolution} introduces this notion, where learning two adjacent high-entropy evolution times can provide a measure of the evolution time width that each phase-winding spans. Thus, from this, evolution times can be chosen which align with any grid-point including immediately prior to $t_{\max}$, which then gives high-accuracy QPE~\cite{pelofske2026learningintegerwindingevolution}.

Finally, there are existing techniques to ensure that this type of failure mode does not occur, and moreover that ringing even near to the level we describe here can be easily avoided. Standard methods include more advanced coherent tapered QPE techniques which ensure phase probabilities exist in well-defined confidence band intervals~\cite{Patel_2026}. The other natural way to avoid this condition is to learn evolution times that closely approximate zero Shannon entropy for standard QPE, as opposed to maximizing Shannon entropy~\cite{pelofske2026learningintegerwindingevolution}.

\section*{Acknowledgments}
\label{sec:acknowledgments}
We thank Yigit Subasi, David Raveh, and Akram Touil for productive discussions. 
This work was supported by the U.S. Department of Energy through the Los Alamos National Laboratory. Los Alamos National Laboratory is operated by Triad National Security, LLC, for the National Nuclear Security Administration of the U.S. Department of Energy (Contract No. 89233218CNA000001). 
This material is based upon work supported by the U.S. Department of Energy, Office of Science, National Quantum Information Science Research Centers, Quantum Science Center. LA-UR-26-31253.


\bibliographystyle{apsrev4-2-titles}
\bibliography{references}
\end{document}